\documentclass[11pt,a4paper]{article}
\usepackage{amsmath,amssymb,amsthm,mathtools}
\usepackage{times}
\usepackage[T1]{fontenc}
\usepackage{lmodern}
\usepackage{microtype}
\usepackage{booktabs,tabularx,array}
\usepackage[hidelinks]{hyperref}
\usepackage[nameinlink,noabbrev,capitalise]{cleveref}

\usepackage{orcidlink}

\usepackage[margin=28mm]{geometry}
\allowdisplaybreaks[1]
\newtheorem{theorem}{Theorem}
\newtheorem{lemma}[theorem]{Lemma}
\newtheorem{observation}{Observation}
\newtheorem{corollary}[theorem]{Corollary}

\theoremstyle{definition}

\newcommand{\Pclass}{\mathsf{P}}
\newcommand{\NP}{\mathsf{NP}}
\newcommand{\FPT}{\mathsf{FPT}}
\newcommand{\HHI}{\operatorname{HHI}}
\newcommand{\MaxAcq}{\textup{\textsf{Acquirer Maximization}}}
\newcommand{\MaxTar}{\textup{\textsf{Target Maximization}}}
\newcommand{\MinSel}{\textup{\textsf{Minimum-HHI Selection}}}
\newcommand{\MaxSel}{\textup{\textsf{Maximum-HHI Selection}}}
\newcommand{\Nthree}{\textup{\textsf{Numerical 3-Dimensional Matching}}}
\newcommand{\ThreePart}{\textup{\textsf{3-Partition}}}
\newcommand{\Part}{\textup{\textsf{Partition}}}

\title{Acquisitions and Firm Selection under the Herfindahl-Hirschman Index: Algorithms and Complexity}
\author{
    Yongjie Yang\,\orcidlink{0000-0002-7731-6818}\\[3pt]
    \small\href{mailto:yyongjiecs@gmail.com}{\texttt{yyongjiecs@gmail.com}}
}

\date{}

\begin{document}

\maketitle

\begin{abstract}
The Herfindahl--Hirschman index (HHI) is a widely used
measure of concentration based on the distribution of
market shares. We investigate the computational complexity
of two families of combinatorial optimization problems
concerning acquisitions and firm selection under the HHI.
Subject to a bound on the increase in HHI, maximizing
the number of active acquirers is polynomial-time solvable,
whereas the decision problem of maximizing the number
of acquired firms is strongly NP-complete even when each
acquirer may acquire at most two targets and every
acquisition is admissible. 
We also identify several tractable cases and establish
fixed-parameter tractability with respect to the requested
number of acquired firms.
For firm selection, we show that both minimizing and
maximizing the HHI of a prescribed number of firms
are polynomial-time solvable.
Under matroid constraints, however, minimizing the HHI
remains polynomial-time solvable, whereas maximizing
it is NP-complete even when exactly one firm must be
selected from each of a collection of disjoint pairs.
\end{abstract}


\section{Introduction}\label{sec:intro}

Mergers and acquisitions are common forms of corporate
restructuring through which firms may expand their businesses,
achieve economies of scale, acquire new technologies, or enter
new markets. While mergers and acquisitions may generate
substantial economic benefits, they may also raise concerns
about market competition. In particular, mergers and
acquisitions involving competing firms reduce the number of
independent competitors in a market and may increase the
market power of the remaining firms. A reduction in competition
may, in turn, lead to higher prices, reduced consumer choice,
and weaker incentives for innovation. In the extreme case,
a series of mergers and acquisitions may lead to the
monopolization of a market. Consequently, assessing the
impact of mergers and acquisitions on market concentration
constitutes an important aspect of competition policy and
antitrust enforcement~\cite{MergerGuidelines2023}.

Among the most widely used measures of market concentration
is the Herfindahl--Hirschman index (HHI)
\cite{Hirschman1964,MergerGuidelines2023}.
Let $F=\{f_1,\ldots,f_n\}$ be a set of firms operating
in a given market, and let $w(f_i)$ denote the size of
firm $f_i$ within that market. Depending on the market
under consideration, firm size may be measured in terms
of sales revenue, sales volume, production capacity, or
other relevant indicators of economic activity
\cite[Section~4.4]{MergerGuidelines2023}. 
The market share of firm $f_i$ is given by
$s_i=w(f_i)/\sum_{j=1}^{n}w(f_j)$, and the HHI is defined as
$\HHI(F)=\sum_{i=1}^{n}s_i^2$. 
In merger control, the HHI is often reported on a
percentage-based scale, yielding the equivalent measure
$10^4\HHI(F)$ and allowing regulatory thresholds to be
expressed in HHI points~\cite{MergerGuidelines2023}. 
The HHI takes into account both the number of firms in
a market and the distribution of their market shares,
assigning greater weight to larger firms through its
quadratic structure. 
For a market consisting of $n$ firms, the minimum
possible HHI is $1/n$, attained when all firms have
equal market shares. The maximum possible HHI over
all markets is $1$, attained in a monopoly.
On the percentage scale, these values correspond
to $10{,}000/n$ and $10{,}000$, respectively. 

The practical significance of the HHI is particularly
evident in merger control, where both the level of market
concentration following a merger and the increase in market
concentration resulting from the merger are taken into
consideration. For instance, according to the 2023 Merger
Guidelines jointly issued by the U.S. Department of Justice
(DOJ) and the Federal Trade Commission (FTC), a merger
resulting in a post-merger HHI exceeding $1{,}800$ points
and an increase in HHI exceeding $100$ points gives rise
to a rebuttable structural presumption of competitive harm.
A similar presumption arises when the merged firm has a
market share exceeding $30\%$ and the merger increases
the HHI by more than $100$ points
\cite[Guideline~1]{MergerGuidelines2023}.
Although these concentration measures alone do not
determine the legality of a merger, they play an important
role in the assessment of its potential effects on
competition.\footnote{For example, the proposed acquisition
of Milnot Holding Corporation, the parent company of
Beech-Nut, by Heinz would have increased the HHI in the
U.S. jarred baby food market from $4{,}775$ to $5{,}285$.
In 2001, the U.S. Court of Appeals for the District of
Columbia Circuit ordered the entry of a preliminary
injunction against the proposed acquisition
\cite{FTCHeinz2001}.}
%
%A notable example illustrating the role of the HHI in merger control is the proposed acquisition of Milnot Holding Corporation, the parent company of Beech-Nut, by Heinz in the United States. At the time, Heinz and Beech-Nut were the second- and third-largest producers of prepared baby food in the country,  espectively. The proposed acquisition would have reduced the number of major competitors in the U.S. jarred baby food market from three to two and increased the HHI from $4{,}775$ to $5{,}285$, an increase of $510$ points. The resulting increase in market concentration was a central consideration in the decision of the U.S. Court of Appeals for the District of Columbia Circuit to order the entry of a preliminary injunction against the proposed acquisition in 2001~\cite{FTCHeinz2001}.

While calculating the change in HHI resulting from a
specified acquisition is computationally straightforward,
a more challenging question arises when multiple
acquisition opportunities are available. In particular,
given a collection of potential acquirers and targets,
how many acquisitions can be realized without increasing
market concentration beyond a prescribed limit?
Even when the set of firms to be acquired is fixed,
the answer may depend on who acquires whom.

To illustrate this, consider two potential acquirers,
each with a market share of $10\%$, and two potential
targets with market shares of $3\%$ and $2\%$,
respectively. Assume that all other firms remain
independent and their market shares remain unchanged.
If each acquirer acquires one target, the HHI increases
by
$(10+3)^2+(10+2)^2-2\cdot10^2-3^2-2^2=100$ points. In contrast, if one acquirer acquires both
targets, the HHI increases by $(10+3+2)^2-10^2-3^2-2^2=112$ 
points. Thus, if the permitted increase in HHI is
$100$ points, the former acquisition plan is feasible,
whereas the latter is not. 
%The additional $12$ points in the latter plan arise from bringing the two targets under common ownership. This example illustrates that the overall concentration effect of multiple acquisitions cannot, in general, be determined by simply adding their individual effects.

Motivated by the above observations, we study a family
of combinatorial optimization problems concerning
acquisitions subject to constraints on market
concentration. We model the admissible acquisition
relationships by a vertex-weighted bipartite graph,
where one partite set consists of potential acquirers,
the other consists of potential targets, and an edge
indicates that the corresponding acquisition is
admissible. Each vertex is associated with a weight
representing the size of the corresponding firm.
An acquisition plan can then be represented by a
collection of vertex-disjoint stars centered at
potential acquirers. We consider two natural objectives,
namely, maximizing the number of firms making at least
one acquisition and maximizing the number of firms
being acquired, subject to a prescribed upper bound
on the increase in HHI. We also investigate the impact
of imposing additional restrictions on the number of
targets that each acquirer may acquire and on the
market shares of the resulting firms. 
%Throughout our analysis, we assume that the sizes of firms are additive under acquisitions and that the total size of the market remains unchanged. This provides a static model of the concentration effects of acquisitions, abstracting away from subsequent changes in prices, demand, production, and competitive behavior.

A complementary question concerns the selection of
firms with the objective of controlling concentration
within the selected collection. Consider, for example,
a purchaser wishing to select a prescribed number of
suppliers from a pool of qualified suppliers. If the
sizes of the suppliers are measured in terms of their
available production capacities, excessive concentration
of capacity among a small number of selected suppliers
may indicate a potential dependence on these suppliers.
The purchaser may therefore be interested in selecting
a collection of suppliers whose production capacities
are relatively evenly distributed. Additional
requirements may arise, for instance, when the purchaser
wishes to select a prescribed number of suppliers from
each of several geographic regions. These considerations
motivate the study of the problem of selecting a
prescribed number of firms such that the HHI computed
with respect to the selected firms is minimized.
We also consider the corresponding maximization problem,
which allows us to determine the largest concentration
attainable under the same selection constraints. 
%
%From a computational perspective, the acquisition and selection problems exhibit different mathematical structures. In the acquisition setting, the total size of the market remains unchanged, and the main difficulty arises from the quadratic interactions among firms assigned to the same acquirer. In the election setting, the market shares of the selected firms are renormalized with respect to their aggregate size. Consequently, both the numerator and the denominator of the resulting concentration measure depend on the selection. It is therefore natural to investigate how these structural differences affect the computational complexity of the problems, which restrictions lead to polynomial-time solvability, and whether computational intractability can be circumvented by exploiting natural parameters of the underlying instances.

\paragraph{Related work.}
The acquisition model is closely related to quadratic
load balancing, which has been studied since the 1970s
in the context of storage allocation
\cite{ChandraWong1975,CodyCoffman1976}.
Approximation schemes for scheduling with an $\ell_p$
objective, including the $\ell_2$ objective, were
developed by Alon et al.~\cite{AlonAzarWoegingerYadid1998}.
Easton and Wong~\cite{EastonWong1975} investigated
quadratic load balancing subject to cardinality
constraints. Our acquisition model differs from
these classical scheduling models by incorporating
initial acquirer sizes, eligibility constraints,
optional assignments of targets, and an upper bound
on the increase in concentration.

The firm selection model is closely related to convex
and nonlinear matroid optimization
\cite{BersteinEtAl2008,Onn2003}.
In fact, the polynomial-time solvability of HHI
minimization under matroid constraints follows from
the general framework of convex matroid optimization
developed by Onn~\cite{Onn2003}.
We provide a direct algorithm exploiting the particular
structure of the HHI objective and establish a
complexity contrast between its minimization and
maximization.

From an economic perspective, horizontal mergers and
their implications for market competition have been
extensively studied
\cite{FarrellShapiro1990,NockeWhinston2010}.
Of particular relevance is the work of Nocke and
Whinston~\cite{NockeWhinston2022} on the theoretical
and empirical foundations of concentration-based
merger screening.
Unlike these studies, which investigate the economic
consequences and regulation of mergers, our work
focuses on the computational complexity of combinatorial
decision problems arising from HHI-based concentration
constraints.

The computational complexity of HHI optimization
has also been investigated in the context of sports
tournaments. Recently, Cs\'aji and Csat\'o
\cite{CsajiCsato2026} studied the problem of determining
match outcomes that maximize the HHI of the resulting
distribution of points in incomplete round-robin
tournaments. In contrast, the combinatorial decisions
in our models concern acquisitions and firm selection.

\paragraph{Contributions.}
Our first result shows that maximizing the number of active
acquirers reduces to the polynomial-time solvable problem
of finding a minimum-cost bipartite matching of a prescribed
cardinality~\cite{AhujaMagnantiOrlin1993}, independently of
the allowed number of targets per acquirer. For maximizing the number of acquired targets, we establish the following results.
\begin{itemize}
\item We obtain a tight complexity boundary in terms of acquisition capacities: capacity one is polynomial-time solvable, and every fixed capacity of at least two yields strong NP-completeness, even with complete eligibility. On general eligibility graphs, strong hardness persists for a fixed increase limit of $100$ points even when every share stays below $30\%$.
\item We identify tractable cases based on the sizes of firms. Equal target sizes permit a minimum-cost flow algorithm for arbitrary eligibility graphs and capacities. For complete eligibility and equal acquirer sizes, we obtain an exact formula when each capacity is two, whereas capacity three already gives strong NP-completeness.
\item We give a deterministic $2^{O(k)}N^{O(1)}$-time algorithm for acquiring $k$ targets, where $N$ is the input length, without restrictions on capacities or firm sizes. In contrast, the problem is NP-hard even for two acquirers with unbounded capacities. For any fixed number of acquirers, it admits a pseudopolynomial algorithm.
\item We extend the algorithms to individual market-share limits. Even with two buyers, a fixed $30\%$ cap alone makes maximizing the number of targets weakly NP-complete.
\end{itemize}
For firm selection, the situation is different. In the absence of additional constraints, a minimum-HHI subset of a given cardinality can be chosen as a consecutive block in the sorted list of firm sizes, while a maximum-HHI subset can be chosen as the union of a prefix and a suffix. Both problems therefore admit $O(n\log n)$-arithmetic-operation algorithms. Minimization remains tractable over the bases of a matroid given by an independence oracle. Maximization, however, becomes NP-complete even for a partition matroid with groups of size two and a requirement of one firm per group. The structural and positive algorithmic results for selection extend to higher integer power concentration indices.

\section{Preliminaries and problem formulations}\label{sec:prelim}
%For ease of mathematical exposition, throughout the remainder of the paper we express market shares as fractions rather than percentages, unless otherwise specified. Accordingly, the HHI takes values in $(0,1]$, and multiplying it by $10{,}000$ yields the conventional percentage-scale HHI used in the introduction.

For a positive integer $n$, let $[n]=\{1,\ldots,n\}$. All firm sizes are positive integers encoded in binary unless otherwise specified. Positive rational sizes can be converted to integers by clearing denominators; the normalized HHI is invariant under a common scaling. We use $w(v)$ to denote the size of firm $v$ and $w(X)=\sum_{v\in X}w(v)$ for a set of firms~$X$. Let $W=w(V)$ be the total size of the market. The fractional-scale HHI of the market is
\begin{equation}\label{eq:hhi}
   \HHI(V)=\sum_{v\in V}\left(\frac{w(v)}{W}\right)^2=\frac{\sum_{v\in V}w(v)^2}{W^2}.
\end{equation}
Its value on the percentage scale is $10^4\HHI(V)$. 
%For $n$ firms, Cauchy--Schwarz yields $1/n\leq \HHI(V)\leq 1$, with the lower bound attained precisely when all sizes are equal. 
We use the fractional scale throughout, except when explicitly discussing percentage-scale HHI points.

\subsection{Constrained acquisitions}\label{sec:acq-model}
An acquisition instance consists of a bipartite graph $G=(A\cup B,E)$, a weight function $w:A\cup B\to\mathbb{Z}_{>0}$, and a capacity function $d:A\to\mathbb{Z}_{\geq 0}$. Here $A$ consists of potential acquirers and~$B$ of potential targets. We call $G$ the \emph{eligibility graph}, where
an edge $ab\in E$ indicates that acquirer $a$
may acquire target $b$. We may cap each~$d(a)$ at $|N_G(a)|$ without loss of generality; an unbounded capacity just means $d(a)=|N_G(a)|$. An acquisition plan is a family $(T_a)_{a\in A}$ such that $T_a\subseteq N_G(a)$, $|T_a|\leq d(a)$, and $T_a\cap T_{a'}=\emptyset$ for distinct acquirers $a,a'$. Thus, every target is acquired by at most one acquirer, and a firm in $A$ cannot itself be acquired. An acquirer is active if $T_a\ne\emptyset$.

The firms after the acquisitions consist of one firm of size $w(a)+w(T_a)$ for each $a\in A$, together with all unacquired targets. 
%The total market size $W$ is unchanged. 
For $T\subseteq N_G(a)$, write
\begin{align}
  c_a(T)&=(w(a)+w(T))^2-w(a)^2-\sum_{b\in T}w(b)^2 \label{eq:cost-definition}\\
   &=2w(a)\sum_{b\in T}w(b)+2\sum_{\{b,b'\}\subseteq T}w(b)w(b').\label{eq:cost-expanded}
\end{align}
The market-wide increase in fractional-scale HHI is  
\begin{equation}\label{eq:delta}
 \Delta\HHI=\frac{C((T_a)_{a\in A})}{W^2},\qquad C((T_a)_{a\in A})=\sum_{a\in A}c_a(T_a).
\end{equation}
%For example, an acquirer with a market share of $20\%$ that acquires two firms of shares $10\%$ and $5\%$ increases the percentage-scale HHI by $700$ points. Adding the two stand-alone increases would give only $600$ points, omitting the interaction of the acquired firms.

As the numerator in \cref{eq:delta} is integral,
an HHI-increase budget $\beta\in\mathbb{Q}_{\geq 0}$
on the fractional scale can equivalently be represented
by the integer budget $D=\lfloor\beta W^2\rfloor$ on $C$.
An upper bound $\gamma$ on the final HHI on the
fractional scale can also be converted into a budget
on its increase.
If $\gamma<\HHI(V)$, the instance is infeasible,
since acquisitions cannot decrease the HHI.
Otherwise, we set
$D=\left\lfloor(\gamma-\HHI(V))W^2\right\rfloor$. 
We formulate the problems in terms of $D$.

\begin{description}
\item[\MaxAcq]
Given an acquisition instance $(G,w,d)$ and nonnegative
integers $D$ and~$k$, is there an acquisition plan
$(T_a)_{a\in A}$ such that
$C((T_a)_{a\in A})\leq D$ and at least $k$
acquirers are active?

\item[\MaxTar]
Given an acquisition instance $(G,w,d)$ and nonnegative
integers $D$ and~$k$, is there an acquisition plan
$(T_a)_{a\in A}$ such that
$C((T_a)_{a\in A})\leq D$ and at least $k$
targets are acquired?
\end{description}
Both decision problems belong to $\NP$. 
%, since a plan and its cost can be verified in polynomial time. 
In the corresponding optimization problems, we maximize the relevant cardinality subject to the budget. 
%The term ``capacity $d$'' refers to the restriction that each acquirer may acquire at most $d$ targets; hardness results for a fixed uniform capacity use that capacity at every acquirer before any harmless capping at its degree.

A fact used repeatedly below is the following marginal-cost identity.
\begin{observation}\label{obs-marginal}
For every $a\in A$, every $T\subseteq N_G(a)$, and every $b\in N_G(a)\setminus T$,
\[
 c_a(T\cup\{b\})-c_a(T)=2w(b)(w(a)+w(T))>0.
\]
Moreover, when the other targets assigned to $a$ are fixed, the cost is strictly increasing in the size of an additional target.
\end{observation}
%\begin{proof}
%Both statements follow immediately from \cref{eq:cost-expanded}.
%\end{proof}

By \cref{obs-marginal}, in both decision problems
we may equivalently replace ``at least $k$'' with
``exactly $k$'', since deleting acquisitions cannot
increase the cost.

One can also model both numerical tests in Guideline~1
in a single scenario. Let $H_0$ and $H_1$ denote the initial and final
HHI on the percentage scale, respectively, and
let $\delta=H_1-H_0$. Let $P$ denote the largest
percentage market share among firms formed by an
acquisition, with $P=0$ for an empty acquisition plan.
Applying these criteria to an acquisition plan as a
whole, the plan avoids both numerical triggers
if and only if
\begin{equation}\label{eq:screen}
    \delta\leq100
    \quad\text{or}\quad
    (H_1\leq1{,}800\ \text{and}\ P\leq30).
\end{equation}
This follows by negating the conjunction of
$\delta>100$ and $(H_1>1{,}800\ \text{or}\ P>30)$.
Thus, one may solve two optimization problems and
take the better feasible outcome. The first uses
only the increase budget, whereas the second imposes
both a final-HHI bound and a market-share limit on
active acquirers. We also study a stricter setting in
which a market-share limit is imposed on every
resulting firm independently of the HHI increase.
These are aggregate screening conditions motivated
by the merger guidelines \cite{MergerGuidelines2023}.
They are adopted for our combinatorial model and
are not intended to be equivalent to
transaction-by-transaction merger review.

%
%\paragraph{Interpreting the limits.}
%Write $H_0$ and $H_1$ for the initial and final HHI in percentage-scale points, and let $\delta=H_1-H_0=10^4 C/W^2$. If an analyst imposes both $\delta\leq b$ and $H_1\leq t$, the effective upper bound on $\delta$ is $\min\{b,t-H_0\}$. A negative bound rules out every plan. In contrast, to exclude only the conjunction $H_1>t$ and $\delta>b$, the upper bound is $\max\{b,t-H_0\}$. For example, with $H_0=1{,}650$, $t=1{,}800$, and $b=100$, the respective limits are $100$ and $150$ points.
%
%One can also model both numerical tests in Guideline~1 in a single scenario. Let $P$ denote the largest percentage share among firms formed by an acquisition, with $P=0$ for an empty plan. Applying the tests to the aggregate change and to each resulting merged firm, a plan avoids both numerical triggers exactly when
%\begin{equation}\label{eq:screen}
%  \delta\leq100 \quad\text{or}\quad
%  (H_1\leq1{,}800\ \text{and}\ P\leq30).
%\end{equation}
%This follows by negating $\delta>100$ and $(H_1>1{,}800\ \text{or}\ P>30)$ taken together. Thus one may solve two optimization problems and take the better feasible outcome. The first uses only the increase budget. The second uses a final HHI bound and a share limit on active acquirers. We also study a stricter policy that imposes a share limit on \emph{every} resulting firm independently of the HHI increase. These are aggregate scenario tests motivated by the guidelines \cite{MergerGuidelines2023}.

\subsection{Firm selection}\label{sec:sel-model}
Let $F$ be a set of $n$ firms of positive sizes $w(v)$, $v\in F$. For a nonempty selection $X\subseteq F$, its \emph{within-selection HHI} is
\begin{equation}\label{eq:selhhi}
 h(X)=\frac{Q(X)}{S(X)^2},\qquad S(X)=\sum_{v\in X}w(v),\qquad Q(X)=\sum_{v\in X}w(v)^2.
\end{equation}
The normalization by $S(X)$ is essential. If the denominator were the total size of $F$, minimizing the resulting sum over a prescribed number of firms would merely require selecting the smallest firms. In contrast, \cref{eq:selhhi} measures the distribution of size \emph{within} the selected collection. In particular, for $|X|=k$, writing $\mu=S(X)/k$ and $\sigma^2=Q(X)/k-\mu^2$ gives
\[
 h(X)=\frac{1}{k}\left(1+\frac{\sigma^2}{\mu^2}\right).
\]
Thus minimizing within-selection HHI for a fixed $k$ is equivalent to minimizing the coefficient of variation of the selected sizes (with population variance).

Given $F$, an integer $k\in[n]$, and a rational threshold $\theta$, \MinSel{} asks whether a size-$k$ subset $X$ satisfies $h(X)\leq\theta$; \MaxSel{} asks whether one satisfies $h(X)\geq\theta$. We also study these problems when a matroid on $F$ specifies admissible selections and the selected set must be a base. 

Recall that a matroid (see, e.g.,
\cite{KorteVygen2018,Oxley2011}) is a pair $(F,\mathcal I)$, where the independent sets $\mathcal I$ form a nonempty hereditary family satisfying the augmentation axiom. Every base is a maximal independent set, and all bases have a common cardinality, the rank. We assume positive rank. A rank-$k$ uniform matroid models unrestricted size-$k$ selection. A partition matroid with disjoint groups and upper quotas models groupwise selection; requiring a base fills all quotas when each quota does not exceed its group size. We assume a matroid is supplied through an independence oracle when analyzing the number of oracle calls.

\section{Acquisition problems}\label{sec:acq}

In this section, we investigate the computational
complexity of the two acquisition problems introduced
in \cref{sec:acq-model}.
While \MaxAcq{} is polynomial-time solvable in general,
\MaxTar{} is computationally intractable even under
rather restrictive conditions. We identify several
polynomial-time solvable special cases of the latter
problem, develop parameterized and pseudopolynomial
algorithms, and investigate the effect of imposing
additional limits on individual market shares.

\subsection{The number of active acquirers}

The key observation for solving \MaxAcq{} is that
allowing an acquirer to acquire more than one target
does not help increase the number of active acquirers
under a given HHI-increase budget. Consequently,
the problem can be reduced to a minimum-cost
bipartite matching problem.

\begin{theorem}\label{thm:matching}
\MaxAcq{} is polynomial-time solvable.
Its optimization version is also polynomial-time solvable.
\end{theorem}

\begin{proof}
If an acquisition plan activates at least $k$ acquirers, choose one target from each of $k$ active acquirers and delete all other acquisitions. By \cref{obs-marginal}, this cannot increase the cost. The remaining acquisitions constitute a matching of size $k$ in the bipartite graph obtained from $G$ by deleting acquirers of capacity zero. Conversely, every matching of size $k$ in this graph constitutes a feasible plan activating $k$ acquirers, subject to the budget.

Assign cost $2w(a)w(b)$ to each remaining edge $ab$. By \cref{eq:cost-expanded}, the cost of the matching is exactly the numerator of the corresponding HHI increase. A minimum-cost matching of cardinality~$k$ can be computed by a standard minimum-cost flow algorithm \cite{AhujaMagnantiOrlin1993}; if there is no such matching, the answer is no. Otherwise, compare its cost with $D$. Trying all possible cardinalities, or using binary search because feasibility is monotone, solves the optimization version as well.
\end{proof}

When every acquirer can acquire at most one target, the number of active acquirers equals the number of acquired targets. Applying \cref{thm:matching} yields the following result.

\begin{corollary}\label{cor:capacity1}
\MaxTar{} with capacity at most one is polynomial-time solvable.
\end{corollary}

In particular, an upper bound of two on the number of targets per active acquirer does not make \MaxAcq{} harder. The next subsection shows that this upper bound already suffices for hardness for \MaxTar{}.

\subsection{Hardness for the number of acquired targets}\label{sec:hard}
\begin{theorem}\label{thm:n3dm}
For every fixed integer $d\geq 2$, \MaxTar{} is strongly NP-complete even with complete bipartite eligibility, uniform capacity $d$, and $k=|B|=2|A|$. The same holds for unbounded capacities.
\end{theorem}

\begin{proof}
Membership in $\NP$ is obvious. We reduce from \Nthree{} \cite[Problem~SP16]{GareyJohnson1979}, which is strongly NP-complete. The input consists of three disjoint sets $X,Y,Z$, each of size $m$, positive integer sizes $s(u)$ for their elements, and a positive integer $H$, with $\sum_{u\in X\cup Y\cup Z}s(u)=mH$. The question is whether the elements can be partitioned into $m$ triples, each containing one element from each set and having total size $H$. We may assume $s(u)\leq H$ for every element: otherwise output the fixed no-instance with one acquirer, two targets, all sizes equal to one, complete eligibility, $k=2$, and $D=0$, with the desired capacity.

Create one acquirer $a_x$ for every $x\in X$, with size $w(a_x)=s(x)$. For each $y\in Y$, create a target $b_y$ of size $10H+s(y)$, and for each $z\in Z$ create a target $b_z$ of size $14H+s(z)$. Every target is eligible for every acquirer. Give each acquirer capacity $d$, or unbounded capacity in the unbounded variant. Let $k=2m$, and put $L=25H$. The total size of the market is $mL$. Denote the initial sum of squared firm sizes by $Q_0=\sum_{v\in A\cup B}w(v)^2$. Set the budget to
\begin{equation}\label{eq:n3dmbudget}
 D=mL^2-Q_0.
\end{equation}
This is positive: using $s(u)\leq H$, we have $Q_0\leq m(H^2+(11H)^2+(15H)^2)=347mH^2<625mH^2=mL^2$.

If there is a numerical matching, let the acquirer corresponding to the $X$-element of each triple acquire the two targets corresponding to its other elements. The capacity constraints are satisfied, all targets are acquired, and each resulting firm has size $L$. By \cref{eq:delta}, the cost equals $D$.

Conversely, suppose all $2m$ targets are acquired at cost at most $D$. The post-acquisition market has exactly $m$ firms, one for each acquirer, including any inactive ones. Write $\lambda_a=w(a)+w(T_a)$ for their sizes. We have $\sum_a\lambda_a=mL$, and
\[
  \sum_{a\in A}\lambda_a^2\geq \frac{(mL)^2}{m}=mL^2.
\]
The budget implies $\sum_a\lambda_a^2\leq Q_0+D=mL^2$. Therefore equality must hold in Cauchy--Schwarz, so every final size is exactly $L$.

An acquirer with at most one target has size at most $16H<L$. An acquirer with at least three targets has size greater than $30H>L$. Two targets corresponding to $Y$-elements give size at most $23H<L$, while two corresponding to $Z$-elements give size greater than $28H>L$. Consequently, every acquirer receives precisely one target of each type. For $a_x$ assigned $b_y,b_z$, the equality of final sizes reads $s(x)+s(y)+s(z)+24H=25H$. Thus $\{x,y,z\}$ is a triple of total size $H$. Disjointness and the requirement to acquire all targets give a numerical matching.

The construction is polynomial, and all numerical values in it are polynomially bounded in $m$ whenever the sizes and $H$ in the source instance are. Hence the hardness is strong. The argument does not rely on a finite upper bound on capacity beyond the availability of two slots.
\end{proof}

The proof shows that the normalized HHI budget in these instances is exactly the increase needed to attain the theoretical minimum $1/m$ for a market of $m$ firms. It is not a reduction from the problem of merely finding a feasible capacitated assignment, which on the complete graph is trivial.

\paragraph{Fixed thresholds.}
Hardness with an input budget leaves open the possibility that a particular numerical cutoff simplifies the problem. The next construction fixes the cutoff while keeping every resulting share below $30\%$.

\begin{theorem}\label{prop:integer}
For either fixed increase limit $b\in\{1,100\}$ in percentage-scale points, \MaxTar{} is strongly NP-complete with capacity two and $k=|B|$, even when the initial HHI exceeds $1{,}800$ points and every resulting firm has share below $30\%$ under every plan. In particular, strong NP-completeness holds for the test in \cref{eq:screen} and for the conjunction of a $100$-point increase limit and a $30\%$ share cap.
\end{theorem}

\begin{proof}
Start with the capacity-two instances of \cref{thm:n3dm}. Denote their total size by $W$ and their cost budget by $D$. We have $0\leq D\leq W^2$, by \cref{eq:n3dmbudget}
in the main case and directly for the trivial
no-instance. Add a new acquirer and a new target, each of size $W$, joined only to each other. Since every target must be acquired, this edge adds exactly $2W^2$ to the cost. Set
\[
 K=D+2W^2,\quad M=K+1,\quad
 R=\left\lceil\sqrt{10^4 K M^2/b}\right\rceil,\quad U=R/M .
\]
Let $q=3$ if $b=100$, and let $q=4$ if $b=1$.
Add $q$ isolated acquirers, each of size $(U-3W)/q$.
The new total market size is $U$.
Since $K\geq 2W^2$ and $b\leq 100$, we have
$U\geq 10\sqrt{2}W>14W$, so all sizes are positive. Give every added acquirer capacity two, and set
$k'=|B|+1$, where $B$ is the set of targets in
the original instance. Thus, every target in the
constructed instance must be acquired.
To obtain integer firm sizes, scale all sizes
by $qM$. The total market size becomes
$U'=qMU=qR$, and we set the cost budget to
\[
    D'=\left\lfloor\frac{b(U')^2}{10^4}\right\rfloor.
\]

If $b=100$, the three isolated firms together account
for more than $11/14$ of the market, and their
contribution alone to the initial HHI exceeds
$10^4(11/14)^2/3>1{,}800$ points.
Moreover, since $K\leq 3W^2$, we have
$U<10\sqrt{3}W+1/M<18W$.
Thus, each isolated firm has a market share of
$(U-3W)/(3U)<5/18<30\%$.

If $b=1$, we have $U\geq 100\sqrt{2}W>140W$.
The four isolated firms therefore contribute more than
$10^4(137/140)^2/4>1{,}800$ points to the initial HHI,
and each has a market share below $25\%$.

In both cases, every other resulting firm has size
at most $2W$, so its market share is below $1/7$.
Consequently, the initial HHI exceeds $1{,}800$
points, and no acquisition plan violates the
$30\%$ market-share cap.
For $b=100$, since concentration cannot decrease,
\cref{eq:screen} reduces to $\delta\leq 100$
on these instances. 

By rounding upward, $100\sqrt{K/b}\leq U<100\sqrt{K/b}+1/M$, whence
\[
 K\leq bU^2/10^4
 <K+\frac{2\sqrt{bK}}{100M}+\frac{b}{10^4M^2}<K+1 .
\]
The last inequality uses $b\leq100$ and $\sqrt K<M$. Before scaling, a plan acquiring every target has
integer cost $C+2W^2$, where $C$ is the cost of its
restriction to the original instance. After scaling,
its cost is $C'=(qM)^2(C+2W^2)$.
Its HHI increase is at most $b$ points if and only if
$C'\leq D'$, or equivalently,
\[
    C+2W^2\leq \frac{bU^2}{10^4}.
\]
By the above inequalities and the integrality of $C$
and $K$, this holds if and only if $C\leq D$.
Since every original acquisition plan acquiring all
targets can be extended by the forced edge, the
correctness of the reduction follows.

The ceiling defining $R$ can be computed by integer
comparisons. All numerical values in the constructed
instance are polynomially bounded on the strongly
NP-hard source family. This establishes strong
NP-hardness. Membership in $\NP$ follows from
\cref{sec:acq-model}. 
\end{proof}

\subsection{Equal target sizes and equal acquirer sizes}\label{sec:equal}
The hard instances in \cref{thm:n3dm} use differing firm sizes. We next investigate equality restrictions on either side of the bipartition.
\begin{theorem}\label{thm:equal-targets}
If all targets have the same size, \MaxTar{} is polynomial-time solvable for arbitrary eligibility graphs, arbitrary acquirer sizes, and arbitrary capacities.
\end{theorem}

\begin{proof}
Let $p$ be the common target size. By \cref{eq:cost-expanded}, the cost of assigning $j$ targets to $a$ is
\[
 g_a(j)=2w(a)pj+p^2j(j-1),\qquad j\in\{0,\ldots,d(a)\}.
\]
The successive marginal costs are increasing:
\[
 g_a(j)-g_a(j-1)=2p(w(a)+(j-1)p),\qquad j\geq 1.
\]
Construct a directed flow network with source $s$, sink $t$, and a vertex for each element of $A\cup B$. Create an arc $s\to b$ of capacity one and cost zero for each $b\in B$. For each eligible pair $ab\in E$, add an arc $b\to a$ of capacity one and cost zero. For each $a\in A$, add $d(a)$ parallel arcs $a\to t$, each of capacity one, with costs $g_a(j)-g_a(j-1)$ for $j=1,\ldots,d(a)$.

Every integral flow of value $k$ assigns $k$ distinct targets to acquirers and respects their capacities. When $j$ units pass through $a$, a minimum-cost realization can use its $j$ cheapest outgoing arcs; their costs telescope to $g_a(j)$. Conversely, any plan acquiring $k$ targets gives an integral flow using precisely these cheapest slots and having the same cost as the plan. Thus the minimum cost of a flow of value $k$ equals the minimum plan cost, with infeasibility in one problem implying infeasibility in the other. The network has polynomial size because capacities have been capped at the degrees. Integrality and polynomial-time solvability of minimum-cost flow \cite{AhujaMagnantiOrlin1993} complete the proof.
\end{proof}

For equal acquirer sizes, we obtain a sharp dichotomy in the case of complete eligibility. We first make an observation valid for arbitrary acquirer sizes under complete eligibility.

\begin{lemma}\label{lem:lightest}
Suppose eligibility is complete and there exists a plan acquiring $k$ targets. There is a minimum-cost such plan in which the $k$ smallest targets are acquired (with arbitrary fixed tie-breaking among targets of equal size).
\end{lemma}

\begin{proof}
If an acquired target is larger than an unacquired target, replace the former by the latter at the same acquirer. Complete eligibility preserves feasibility, and \cref{obs-marginal} implies that the cost decreases. If the sizes are equal, it is unchanged. Repeating the exchange (breaking ties according to the fixed tie-breaking) gives the desired target set without increasing the cost.
\end{proof}
\begin{theorem}\label{thm:equal-acquirers}
Suppose eligibility is complete, the $m$ acquirers have the same size $a_0$, and each has capacity two. Let $x_1\leq\cdots\leq x_{|B|}$ be the sorted target sizes. For every $k\leq\min(2m,|B|)$, the minimum cost of acquiring exactly $k$ targets is
\begin{equation}\label{eq:pairformula}
 2a_0\sum_{i=1}^{k}x_i+2\sum_{i=1}^{r}x_i x_{2r+1-i},\qquad r=\max\{0,k-m\}.
\end{equation}
There is no feasible plan for greater $k$. The optimization problem can be solved in polynomial time.
\end{theorem}

\begin{proof}
By \cref{lem:lightest}, we may fix the selected target sizes to be $x_1,\ldots,x_k$. The linear part of the cost in \cref{eq:cost-expanded} is therefore fixed at $2a_0\sum_{i=1}^{k}x_i$, regardless of the assignment. In addition, each acquirer with two targets of sizes $x$ and $y$ contributes a pair cost of $2xy$. If a plan uses $q$ such pairs, it uses $k-q$ active acquirers. Thus $q\geq r$, and if $q>r$ there is an inactive acquirer onto which one target of a pair can be moved, strictly reducing the cost. So precisely $r$ pairs are used in a minimum-cost plan.

We may assume that the $2r$ smallest selected targets occur in pairs: if a paired target has size greater than that of an unpaired target, swapping them reduces (or, for equal sizes, preserves) the pair cost without affecting any other terms. It remains to pair the sorted list $x_1,\ldots,x_{2r}$ at minimum total product. Pairing its smallest and largest elements is optimal for at least one minimum-cost pairing. Indeed, if values $x$ and $z$, respectively smallest and largest, are paired with~$u$ and $v$ instead, replacing those two pairs by $(x,z)$ and $(u,v)$ changes the sum of products by
\[
 xz+uv-xu-vz=-(v-x)(z-u)\leq0.
\]
Apply the same exchange inductively to the remaining elements. We obtain the pairs $(x_i,x_{2r+1-i})$ for $i\in[r]$, giving \cref{eq:pairformula}. The indicated pairs and the remaining single targets use at most~$m$ acquirers and hence realize the bound. Comparing the formula with the budget for successive values of $k$, or by binary search, solves the problem.
\end{proof}

\begin{theorem}\label{thm:3partition}
For every fixed $d\geq 3$, \MaxTar{} is strongly NP-complete with complete eligibility, uniform capacity $d$, and equally sized acquirers. The same holds with unbounded capacities.
\end{theorem}

\begin{proof}
Reduce from \ThreePart{} \cite[Problem~SP15]{GareyJohnson1979}. We are given $3m$ positive integer sizes $x_1,\ldots,x_{3m}$ and a positive integer $H$ with $H/4<x_i<H/2$ and $\sum_i x_i=mH$. The question is whether the sizes can be partitioned into $m$ triples, each of sum $H$. Create $m$ acquirers of size one and $3m$ targets of sizes $x_i$, with all edges present and all capacities set to $d$, or unbounded. Set $k=3m$ and
\[
 D=m(H+1)^2-\left(m+\sum_{i=1}^{3m}x_i^2\right).
\]
The budget is positive: $\sum_i x_i^2<(H/2)\sum_i x_i=mH^2/2$. If a 3-partition exists, assign one triple to each acquirer. The cost is exactly $D$. Conversely, a plan acquiring all targets has $m$ resulting firms with a total size of $m(H+1)$, and the cost budget forces equality in the Cauchy--Schwarz lower bound for their sum of squares. Each acquirer therefore receives targets of total size exactly~$H$. The bounds on each $x_i$ imply that each such group contains exactly three targets. These groups form a 3-partition. The integers created by the reduction are polynomially bounded when the source integers are, proving strong hardness. Membership in $\NP$ follows as before.
\end{proof}

Together, \cref{thm:equal-acquirers,thm:3partition} give a complete classification in terms of a fixed uniform capacity for complete eligibility and equal acquirer sizes: capacity at most two is tractable, while every higher capacity is intractable unless $\Pclass=\NP$. By contrast, \cref{thm:equal-targets} is not limited to complete eligibility or small capacities.

\subsection{Parameterized and pseudopolynomial algorithms}\label{sec:parameter}
Although \MaxTar{} is NP-complete already with capacity two, an efficient algorithm is possible when only a small number of targets is to be acquired. For completeness, we handle arbitrary capacities, including unbounded ones.

\begin{theorem}\label{thm:fpt}
\MaxTar{} is fixed-parameter tractable with respect to the requested number~$k$ of acquired targets. More precisely, it has a deterministic $2^{O(k)}N^{O(1)}$-time algorithm, where $N$ is the binary input length.
\end{theorem}

\begin{proof}
The cases $k=0$ and $k>|B|$ are immediate. For $1\leq k\leq|B|$, use color-coding \cite{AlonYusterZwick1995}. We first describe an algorithm for a fixed coloring $\chi:B\to[k]$ that computes the minimum cost of a plan acquiring exactly one target of each color.

For each $a\in A$ and each $i\in[k]$, let $b(a,i)$ be a minimum-size target of color $i$ adjacent to $a$, if one exists. For a color set $J\subseteq[k]$, define
\[
 f_a(J)=\begin{cases}
 c_a(\{b(a,i):i\in J\}), & |J|\leq d(a)\text{ and every }b(a,i)\text{ exists},\\
 +\infty,&\text{otherwise}.
 \end{cases}
\]
In particular, $f_a(\emptyset)=0$. This is the minimum cost of assigning one target of every color in~$J$ to $a$ and no other targets. The claim follows from the monotonicity in each target size in \cref{obs-marginal}. The representatives of different colors are necessarily distinct. After the minimum-size representatives have been found by scanning the edges, all values $f_a(J)$ can be computed using \cref{eq:cost-definition} in $O(2^k k)$ arithmetic operations per acquirer (or by incremental subset sums).

Enumerate the acquirers as $a_1,\ldots,a_m$. For $j\in\{0,\ldots,m\}$ and $I\subseteq[k]$, define $F_j(I)$ to be the minimum cost of a plan using only the first $j$ acquirers and acquiring exactly one target of each color in $I$, and no other targets. The initial conditions are $F_0(\emptyset)=0$ and $F_0(I)=+\infty$ for nonempty $I$. Compute
\begin{equation}\label{eq:colorDP}
 F_j(I)=\min_{J\subseteq I}\bigl(F_{j-1}(I\setminus J)+f_{a_j}(J)\bigr).
\end{equation}
To see correctness, the set $J$ in the recurrence records the colors acquired by $a_j$. The remaining colors are handled by the preceding acquirers. Since the color sets are disjoint, no target can appear in both parts. Conversely, splitting a colorful plan according to the colors assigned to $a_j$ gives one of the transitions, whose cost is no greater than the original plan. Induction proves the invariant. The minimum over all colorful plans is $F_m([k])$. The recurrence can be evaluated in $O(m3^k)$ arithmetic operations, because $\sum_{I\subseteq[k]}2^{|I|}=3^k$.

There exists a family of $k$-perfect hash functions from $B$ to $[k]$ of size $2^{O(k)}\log |B|$ (for $|B|\geq2$), constructible in $2^{O(k)}|B|^{O(1)}$ time via the standard derandomization of color-coding \cite{AlonYusterZwick1995}. For every set of $k$ targets, some coloring in this family assigns pairwise distinct colors to its members. The case $|B|=1$ uses the unique coloring. Run the above dynamic program for each coloring, accepting if any minimum cost is at most $D$. By \cref{obs-marginal}, a yes-instance admits a plan with exactly~$k$ targets, which is colorful under some hash function. Every accepted colorful plan is a valid acquisition plan. The claimed deterministic running time follows, as all finite costs and arithmetic operands have polynomial bit length.
\end{proof}

For bounded capacity, this also yields fixed-parameter tractability with respect to the combined parameter consisting of the number of acquirers $m$ and the maximum capacity, since any yes-instance has $k\leq m\max_a d(a)$. Without a capacity bound, even two acquirers suffice for NP-hardness.
\begin{theorem}\label{thm:two}
\MaxTar{} with two equally sized acquirers, unbounded capacities, complete eligibility, and $k=|B|$ is NP-complete.
\end{theorem}

\begin{proof}
Reduce from \Part{} \cite[Problem~SP12]{GareyJohnson1979}. Let the input be positive integers $x_1,\ldots,x_n$ of total size $2H$ (multiplying all input integers by two if necessary makes the total even without changing the answer). Create two acquirers of size one and targets of sizes $x_i$, and allow all acquisitions. Set $k=n$ and
\[
 D=2(H+1)^2-2-\sum_i x_i^2.
\]
If this is negative, the source is a no-instance: a partition into two groups of sum $H$ would imply $\sum_i x_i^2\leq2H^2$. In that case output a fixed no-instance satisfying the stated restrictions, for example a single target of size one, two acquirers of size one, and budget zero. Otherwise the constructed budget is valid. Assigning all targets yields two firms whose total size is $2(H+1)$. Their sum of squares is at least $2(H+1)^2$, with equality precisely if both have size $H+1$. Thus the cost bound is achievable exactly when the targets can be partitioned into two groups of equal total size. The reduction and membership in $\NP$ prove the claim.
\end{proof}

In particular, parameterization by the number of acquirers alone is para-NP-hard, so the problem is not even in XP for this parameter unless $\Pclass=\NP$. The numerical origin of the hardness is reflected in the following pseudopolynomial dynamic program.

\begin{theorem}\label{thm:pseudo}
Let $m=|A|$, $n_B=|B|$, and $W_B=\sum_{b\in B}w(b)$. For arbitrary eligibility and capacities, \MaxTar{} can be solved in
\[
 O\bigl((m+1)n_B (n_B+1)^m(W_B+1)^m\bigr)
\]
arithmetic operations, apart from polynomial-time input preprocessing. In particular, for every fixed $m$ the problem is pseudopolynomial-time solvable.
\end{theorem}

\begin{proof}
Process the targets in an arbitrary order. A state consists of two vectors $\mathbf q=(q_1,\ldots,q_m)$ and $\mathbf s=(s_1,\ldots,s_m)$, where $q_i$ is the number of processed targets assigned to the $i$th acquirer $a_i$, and $s_i$ is their aggregate size. For each such state store the minimum cost of any partial plan realizing the state, or $+\infty$ if none exists. Initially the all-zero state has value zero and every other state has infinite value.

When processing target $b$, of size $x=w(b)$, we may leave it unacquired, in which case the state and cost are unchanged. Alternatively, for each adjacent acquirer $a_i$ with $q_i<d(a_i)$, we can increment $q_i$ by one and $s_i$ by $x$, adding $2x(w(a_i)+s_i)$ to the cost, where $s_i$ in this expression is the previous value. The latter is exactly the marginal cost in \cref{obs-marginal}. Take the minimum over transitions leading to a common state. The state summarizes all information relevant to future transitions, and every target is processed only once, so induction gives the claimed minimum for each state. After all targets have been processed, check whether any state with $\sum_i q_i=k$ has cost at most $D$.

Each $q_i\in\{0,\ldots,n_B\}$ and $s_i\in\{0,\ldots,W_B\}$. Thus there are at most $(n_B+1)^m(W_B+1)^m$ states per layer and at most $m+1$ transitions per state. One may precompute adjacency lists or a Boolean adjacency matrix and index the states by the indicated integer coordinates. The stated time bound counts arithmetic operations on polynomial-bit-length integers. With fixed $m$, it is polynomial in the numerical value $W_B$ and the rest of the input length.
\end{proof}

Combining \cref{thm:two,thm:pseudo}, the problem with two acquirers is weakly NP-complete, in the usual sense of an NP-complete integer problem that admits a pseudopolynomial algorithm.

\subsection{Limits on individual market shares}\label{sec:cap}
A budget on total concentration controls a sum of squares. An individual share limit instead bounds the size of each post-acquisition firm. For a rational $\alpha\in(0,1]$, put $L_\alpha=\lfloor\alpha W\rfloor$. Under a market-wide cap, if any original firm exceeds $L_\alpha$, no plan is feasible, since combining firms can only increase their sizes. After this check the remaining conditions are
\begin{equation}\label{eq:share}
 w(a)+w(T_a)\leq L_\alpha\qquad(a\in A).
\end{equation}
For a cap on merged firms alone, impose \cref{eq:share} only when $T_a\ne\emptyset$ and omit the preliminary check. Both variants allow deletion of any acquisition from a feasible plan.

\begin{theorem}\label{thm:cappos}
With either share limit in addition to the HHI budget, \MaxAcq{} remains polynomial-time solvable. For \MaxTar{}, the polynomial algorithms for equal target sizes and for equal acquirers with complete eligibility and capacity two still apply after feasibility checks. The single-exponential algorithm in $k$ and the pseudopolynomial algorithm for fixed $m$ retain their running-time bounds.
\end{theorem}

\begin{proof}
For \MaxAcq{}, prune to a matching as in \cref{thm:matching} and discard edges $ab$ with $w(a)+w(b)>L_\alpha$. Each remaining matching respects the limit. For targets of common size $p$, replace each capacity by
\[
 \min\{d(a),\max\{0,\lfloor(L_\alpha-w(a))/p\rfloor\}\}.
\]
This exactly enforces the limit for nonempty assignments, so \cref{thm:equal-targets} applies.

For complete eligibility, equal acquirer size $a_0$, and capacity two, consider $k>0$ within the cardinality bound of \cref{thm:equal-acquirers}. Set $u=L_\alpha-a_0$ and $r=\max\{0,k-m\}$. The optimum in \cref{eq:pairformula} is feasible under the cap if and only if
\[
 x_k\leq u \quad\text{and}\quad
 x_i+x_{2r+1-i}\leq u\quad(1\leq i\leq r).
\]
If any test fails, no assignment of $k$ targets satisfies the cap. To see this, start with any feasible assignment. Replacing selected targets by smaller ones preserves feasibility, as does splitting a pair across two buyers. Exchanging a paired target with a smaller singleton only reduces the pair load, and the new singleton fits because it previously belonged to a feasible pair. Finally, in the extreme-pair exchange of \cref{thm:equal-acquirers}, suppose the largest value $z$ was paired with $v$ and the smallest $x$ with $y$. Both new sums $x+z$ and $y+v$ are at most $z+v$. Thus the entire transformation preserves the cap and produces the displayed tests. Conversely, these tests certify the explicit minimum-cost assignment.

In \cref{eq:colorDP}, set $f_a(J)=+\infty$ for nonempty $J$ whenever the minimum-size representatives violate \cref{eq:share}. All other representatives have at least as large a total size, so this rejects exactly the infeasible color sets. In \cref{thm:pseudo}, discard transitions assigning $b$ to $a_i$ whenever $w(a_i)+s_i+w(b)>L_\alpha$. These checks require no additional states.
\end{proof}

\begin{theorem}\label{thm:capalone}
With a fixed share cap of $30\%$, \MaxTar{} is weakly NP-complete even with two equally sized acquirers, unbounded acquisition capacities, and a nonbinding HHI budget. Only two targets are ineligible for acquisition, and every other target is eligible for both buyers. The statement holds for either interpretation of the cap.
\end{theorem}

\begin{proof}
Take a \Part{} instance with positive integers $x_1,\ldots,x_n$ summing to $2H$, after doubling if needed. If some $x_i>H$, replace the instance by the fixed no-instance $(2,2,2)$. Give each buyer size $3$ and each of the $n$ eligible targets size $3x_i$. Add two isolated targets of size $2(H+1)$ each. The total is $W=10(H+1)$, so the cap is $3(H+1)$. Every original firm fits. Set $k=n$ and $D=W^2$, which permits every HHI increase.

All eligible targets must be acquired. Each buyer can receive at most $3H$ in target size, and together they must receive $6H$. Hence both must receive exactly $3H$, which is possible precisely when the original numbers admit an equal partition. Conversely, any such partition gives two merged firms each with share $30\%$ and two independent firms each with share $20\%$. Membership in $\NP$ and the pseudopolynomial algorithm of \cref{thm:cappos} complete the proof.
\end{proof}

\section{Firm selection}\label{sec:selection}
We now consider the within-selection HHI introduced in \cref{sec:sel-model}. The denominator here changes with the selected set, unlike the market-wide denominator in the acquisition problems. This motivates different algorithmic techniques.

For this section it is convenient to consider, more generally, the power concentration measure
\begin{equation}\label{eq:hp}
 h_p(X)=\frac{Q_p(X)}{S(X)^p},\qquad Q_p(X)=\sum_{v\in X}w(v)^p,
\end{equation}
where $p>1$. The HHI is the case $p=2$. Our structural results hold for every real $p>1$; for exact algorithms with binary-encoded integer sizes, we take $p$ to be a fixed integer of at least two. This includes the HHI and ensures that arithmetic and comparisons can be performed exactly with polynomial bit complexity.

\subsection{Unrestricted selection: consecutive blocks and extremes}\label{sec:blocks}
Let the $n$ firms be ordered by nondecreasing size, and write $x_1\leq\cdots\leq x_n$ for these sizes. Firms of equal size are considered distinct, and ties in the ordering may be broken arbitrarily. We identify firms with their positions when describing their subsets.

The following elementary observation controls how the concentration changes when a single selected value is varied.
\begin{lemma}\label{lem:unimodal}
For any positive $S,Q$ and real $p>1$, the function
\[
 \varphi(t)=\frac{Q+t^p}{(S+t)^p},\qquad t>0,
\]
is strictly decreasing for $t<(Q/S)^{1/(p-1)}$ and strictly increasing for $t>(Q/S)^{1/(p-1)}$.
\end{lemma}

\begin{proof}
Differentiation gives
\[
 \varphi'(t)=\frac{p(St^{p-1}-Q)}{(S+t)^{p+1}},
\]
whose sign establishes the result.
\end{proof}

\begin{theorem}\label{thm:interval}
For every $k\in[n]$ and real $p>1$, there exists a size-$k$ subset minimizing $h_p$ that consists of $k$ consecutive firms in the nondecreasing ordering of firm sizes.
\end{theorem}

\begin{proof}
The case $k=1$ is immediate. Suppose $k\geq2$, and choose a minimizing size-$k$ subset $X$ for which its index span $\max X-\min X$ is minimum. Suppose, to the contrary, that $X$ is not a consecutive block. Then there are indices $i=\min X$, $\ell=\max X$ and $j\notin X$ with $i<j<\ell$. Set $x=x_i$, $y=x_j$, and $z=x_\ell$. Necessarily $x\leq y\leq z$.

If $y=x$, replacing $i$ by $j$ leaves the concentration unchanged and strictly reduces the span, a contradiction. Likewise, if $y=z$, replacing $\ell$ by $j$ contradicts the choice of $X$. Hence $x<y<z$.

Let $R_x=Q_p(X\setminus\{i\})/S(X\setminus\{i\})$ and $R_z=Q_p(X\setminus\{\ell\})/S(X\setminus\{\ell\})$. Each is a weighted average of the $(p-1)$st powers of the sizes of the firms retained, with weights proportional to their sizes. Removing the smallest selected size cannot decrease the original weighted average, and removing the largest cannot increase it. Consequently $R_x\geq R_z$.

If $y^{p-1}\leq R_x$, regard $h_p$ as a function of the firm in position $i$ while holding the other selected sizes fixed. By \cref{lem:unimodal}, replacing $x$ by $y$ strictly decreases $h_p$: every point of the interval $(x,y)$ is below the turning point for this function. Otherwise $y^{p-1}> R_x\geq R_z$. Holding the selected firms other than position $\ell$ fixed, the same lemma shows that replacing $z$ by $y$ strictly decreases~$h_p$, because the function is strictly increasing on $[y,z]$. Both cases contradict optimality. Thus $X$ must consist of consecutive firms.
\end{proof}

\begin{theorem}\label{thm:extremes}
For every $k\in[n]$ and real $p>1$, there exists a size-$k$ subset maximizing $h_p$ of the form
\[
 X=\{1,\ldots,i\}\cup\{n-(k-i)+1,\ldots,n\}
\]
for some $i\in\{0,\ldots,k\}$, with an empty prefix or suffix allowed.
\end{theorem}

\begin{proof}
If $k=1$ or $n-k\leq1$, the statement follows directly (all singletons attain the same concentration, and a complement of size at most one is consecutive). Assume $k\geq2$ and $n-k\geq2$. Among maximizing size-$k$ subsets choose $X$ such that the span of its complement $[n]\setminus X$ is minimum. If the complement is consecutive, the statement is proved. Otherwise, there are indices $i=\min([n]\setminus X)$, $\ell=\max([n]\setminus X)$, and $j\in X$ such that $i<j<\ell$.

Fix the selected firms other than position $j$, and use $S=S(X\setminus\{j\})$ and $Q=Q_p(X\setminus\{j\})$ in \cref{lem:unimodal}. Since $x_i\leq x_j\leq x_\ell$, the value at $x_j$ is at most the maximum of the values at~$x_i$ and~$x_\ell$, including when some of the sizes coincide. Exchanging position $j$ with one of $i$ and $\ell$ therefore does not decrease~$h_p$. The exchange removes an extreme index from the complement and inserts a strictly interior index, decreasing its span. This contradicts the choice of $X$.
\end{proof}

\begin{corollary}\label{cor:selectiontime}
\MinSel{} and \MaxSel{} can be solved using $O(n\log n)$ arithmetic operations, or $O(n)$ arithmetic operations if the firm sizes are already sorted. The same holds for their optimization versions and for $h_p$ with any fixed integer $p\geq2$.
\end{corollary}

\begin{proof}
Sort the sizes and compute their prefix sums and the prefix sums of their $p$th powers. By \cref{thm:interval}, it suffices for minimization to examine the $n-k+1$ consecutive blocks of length $k$. By \cref{thm:extremes}, for maximization it suffices to inspect the $k+1$ unions of a prefix and a suffix of the specified lengths. Each candidate's numerator and denominator can be obtained from the prefix sums with a constant number of arithmetic operations (since $p$ is fixed). Comparisons of ratios use cross multiplication of positive denominators, and all integer operands have polynomial bit length.
\end{proof}

It is worth noting that proportional similarity, rather than closeness in absolute size, determines the optimum in the minimum-HHI problem. For instance, for selecting two firms from sizes $10,12,100,103$, the optimal pair is the last two firms. Although their absolute difference is greater than that of the first two, their relative sizes are more similar.

\subsection{Minimization under matroid constraints}\label{sec:matroid}
The interval property is no longer applicable when some subsets of cardinality $k$ are inadmissible. Nevertheless, minimizing concentration remains polynomial-time solvable under a broad class of selection restrictions. In particular, it can accommodate group quotas, graphic matroids and other matroid constraints.

\begin{theorem}\label{thm:matroid}
Given positive integer firm sizes and a positive-rank matroid on $n$ firms represented by an independence oracle, a base minimizing $h_p$ for any fixed integer $p\geq2$ can be computed using $O(n^3)$ independence-oracle calls and $O(n^3\log n)$ arithmetic operations in addition to the oracle calls. In particular, \MinSel{} under matroid base constraints is polynomial-time solvable whenever the oracle is polynomial-time computable.
\end{theorem}

\begin{proof}
Let $X^*$ be any base minimizing $h_p$, and write $s^*=S(X^*)>0$, $q^*=Q_p(X^*)$, and $\rho=q^*/(s^*)^p$. For every base $X$ we have $Q_p(X)\geq\rho S(X)^p$. The convexity of $t\mapsto t^p$ on the positive reals gives
\[
 S(X)^p\geq(s^*)^p+p(s^*)^{p-1}(S(X)-s^*).
\]
With $\lambda^* =p\rho(s^*)^{p-1}=p q^*/s^*$, these inequalities imply
\begin{equation}\label{eq:support}
 Q_p(X)-\lambda^* S(X)\geq q^*-\lambda^*s^*.
\end{equation}
Thus $X^*$ also minimizes the linear weight sum $\sum_{v\in X}(w(v)^p-\lambda^*w(v))$ over all bases. More importantly, every base minimizing this linear sum at $\lambda=\lambda^*$ also minimizes $h_p$. Indeed, it must attain equality in \cref{eq:support}; the two inequalities used to derive it then both hold with equality, implying $Q_p(X)=\rho S(X)^p$.

Although $\lambda^*$ is unknown, we can apply a
standard technique from parametric matroid optimization
\cite{Eppstein1998} to identify a polynomial-size
set of representative parameter values. 
For $\lambda\in\mathbb{R}_{>0}$ assign firm $v$ the linear weight
\[
 \omega_\lambda(v)=w(v)^p-\lambda w(v).
\]
The relative order of the weights of firms $u$ and $v$ with unequal sizes can change only at the positive value
\begin{equation}\label{eq:break}
 \lambda_{uv}=\frac{w(u)^p-w(v)^p}{w(u)-w(v)}.
\end{equation}
For equal sizes their weights are identical for all parameters. The set of distinct values in \cref{eq:break} has cardinality at most $\binom n2$. Sort these values and partition the positive real line into the resulting open intervals and breakpoint singletons. Take one positive rational representative from each open interval (e.g., its midpoint if bounded with positive endpoints, half the first positive breakpoint for the first interval, and the final breakpoint plus one for the last interval), and include each breakpoint itself. If there are no breakpoints, use the representative one.

For every such parameter $\lambda$, compute a minimum-weight base by greedy matroid optimization~\cite{Edmonds1971}: process all elements in nondecreasing order of $\omega_\lambda$ with fixed tie-breaking, inserting an element whenever independence is preserved. At the end a base of minimum total weight is obtained. Within each open interval the order and ties are fixed, so the same base is minimum for every parameter in that interval. Each breakpoint was also included separately. Therefore, for the interval or singleton containing $\lambda^*$, the corresponding greedy base minimizes the linear sum at~$\lambda^*$. By the argument following \cref{eq:support}, that base also minimizes $h_p$. Returning a base of smallest $h_p$ among all computed bases is optimal.

There are $O(n^2)$ representatives. Each greedy computation needs at most $n$ oracle calls and $O(n\log n)$ arithmetic operations to sort the element weights and evaluate the objective; the breakpoints themselves can be sorted in $O(n^2\log n)$ arithmetic operations. All sampled rational parameters and all weights used by the algorithm have polynomial bit length for fixed integer $p$. This establishes the bounds.
\end{proof}
For the HHI the breakpoint formula simplifies to $\lambda_{uv}=w(u)+w(v)$. The theorem can alternatively be obtained from the convex matroid optimization framework of \cite{Onn2003} by maximizing the convex quadratic-over-linear function $S(X)^2/Q(X)$ of the two aggregate statistics. Our direct proof specializes the parametric matroid
optimization approach to the concentration objective,
yielding explicit breakpoint formulas and running
time bounds. It applies as well to cardinality-$k$ independent sets of a matroid of rank at least $k$, by using its rank-$k$ truncation; the oracle for this truncation simply checks independence and cardinality at most $k$.

\subsection{Maximization under partition constraints}\label{sec:maxhard}
The tractability of HHI maximization in \cref{cor:selectiontime} does not extend to partition matroids. Even a very simple grouping restriction makes it intractable.

\begin{theorem}\label{thm:partitionmatroid}
\MaxSel{} under matroid base constraints is
NP-complete for explicitly represented partition
matroids in which every group consists of exactly
two firms and exactly one firm must be selected
from each group.
For this restriction, the problem admits a
pseudopolynomial algorithm.
\end{theorem}

\begin{proof}
For hardness reduce from \Part{} \cite{GareyJohnson1979}. Let the input be positive integers $a_1,\ldots,a_n$; the question is whether signs $\varepsilon_i\in\{-1,1\}$ can be chosen so that $\sum_{i=1}^{n}\varepsilon_i a_i=0$. Let $V=\sum_{i=1}^{n}a_i^2$ and $L=2V+1$. For each $i\in[n]$, create a group containing two firms of sizes $L-a_i$ and $L+a_i$. All sizes are positive integers. Require the selection of exactly one firm from every group. Set
\[
   S_0=nL,\qquad Q_0=nL^2+V,\qquad \theta=Q_0/S_0^2.
\]
A feasible selection $X$ corresponds to a sign vector $\varepsilon$. Writing $\delta=\sum_{i=1}^{n}\varepsilon_i a_i$, its two aggregate statistics are
\[
 S(X)=S_0+\delta,\qquad Q(X)=Q_0+2L\delta.
\]
If the partition exists, choose the signs with $\delta=0$, yielding $h(X)=\theta$. Conversely, the sign of $h(X)-\theta$ is the sign of
\begin{align*}
 &(Q_0+2L\delta)S_0^2-Q_0(S_0+\delta)^2\\
 &\qquad=(2LS_0^2-2Q_0S_0)\delta-Q_0\delta^2\\
 &\qquad=-2VS_0\delta-Q_0\delta^2.
\end{align*}
For $\delta>0$ the expression is strictly negative. For $\delta<0$, its value is $2VS_0|\delta|-Q_0|\delta|^2<0$, since $|\delta|\geq1$ and $Q_0>2VS_0$, the latter inequality following from $L>2V$. Hence $h(X)\geq\theta$ if and only if $\delta=0$. The construction uses numbers of polynomial binary length and establishes NP-hardness. Membership in $\NP$ holds for the explicitly represented partition constraints and rational threshold.

For the pseudopolynomial algorithm on arbitrary pairs of positive integer sizes, process the groups in sequence. For each attainable total selected size $s$, maintain the largest attainable sum of squared selected sizes. Initialize the value for $s=0$ to zero and every other value to $-\infty$. At each group, update the table using the two choices, adding the chosen firm's size to $s$ and its square to the stored value. Keeping only the largest sum of squares for each $s$ is valid because future increments are independent of earlier choices. After all groups have been processed, compare the largest ratio of a stored value to $s^2$ with the threshold, over attainable $s$. If $W_F$ denotes the sum of the sizes of all firms, the algorithm uses $O(n W_F)$ arithmetic operations for $n$ groups. This proves pseudopolynomial solvability.
\end{proof}

Consequently, a polynomial-time algorithm for
\MaxSel{} under general matroid base constraints,
even with unit-cost access to an independence
oracle, would imply $\Pclass=\NP$.

The preceding theorem establishes weak NP-completeness for the paired-choice restriction. The difference between minimization and maximization is not due to difficulty in verifying feasibility: the same partition matroid supports a simple greedy algorithm for every linear objective and, by \cref{thm:matroid}, a polynomial-time algorithm for HHI minimization. The hardness arises from maximizing the normalized quadratic objective.

\section{Discussion and concluding remarks}\label{sec:conclusion}
We have considered two types of combinatorial optimization involving the HHI. For constrained acquisitions, the number of active acquirers can be maximized efficiently because it suffices to give one target to each active acquirer. In contrast, maximizing the number of acquired targets forces the consideration of interactions between targets assigned to the same acquirer. The fixed-threshold results distinguish two sources of hardness. In \cref{prop:integer} the share cap never binds, whereas in \cref{thm:capalone} the HHI budget never binds. The complexity boundaries in \cref{tab:summary}
show that even very small capacities can be a
source of hardness, whereas equality of target
sizes makes each acquirer's cost a discrete-convex
function of the number of assigned targets,
permitting a minimum-cost flow formulation with
increasing marginal costs. For selection, the ratios arising from renormalization have an exploitable ordering structure. They also allow linearization for the purpose of minimizing HHI over matroid bases, but the reverse optimization direction becomes NP-complete under simple quotas.

\begin{table}[htbp]
 \centering\small
 \caption{Complexity of the acquisition and selection problems. Capacity bounds refer to the number of targets per acquirer. Unless otherwise stated, eligibility, firm sizes, and capacities are arbitrary.}\label{tab:summary}
 \begin{tabularx}{\textwidth}{@{}l>{\raggedright\arraybackslash}Xl@{}}
 \toprule
 Problem & Restriction or parameter & Result\\
 \midrule
 \MaxAcq & None & $\Pclass$ (\ref{thm:matching})\\
 \addlinespace[2pt]
 \MaxTar & Capacity at most one & $\Pclass$ (\ref{cor:capacity1})\\
 & Complete eligibility, fixed capacity $d\geq2$ & Strong NPC (\ref{thm:n3dm})\\
 & Capacity two, $100$-point limit and $30\%$ cap & Strong NPC (\ref{prop:integer})\\
 & Two buyers, $30\%$ cap alone & Weak NPC (\ref{thm:capalone})\\
 & All targets of equal size & $\Pclass$ (\ref{thm:equal-targets})\\
 & Complete eligibility, equal acquirers, capacity two & $\Pclass$ (\ref{thm:equal-acquirers})\\
 & Complete eligibility, equal acquirers, fixed capacity $d\geq3$ & Strong NPC (\ref{thm:3partition})\\
 & Number $k$ of acquired targets & $\FPT$ (\ref{thm:fpt})\\
 & Two acquirers, unbounded capacity, complete eligibility & Weak NPC (\ref{thm:two}, \ref{thm:pseudo})\\
 \addlinespace[2pt]
 \MinSel & Cardinality or matroid base constraint & $\Pclass$ (\ref{cor:selectiontime}, \ref{thm:matroid})\\
 \MaxSel & Cardinality constraint & $\Pclass$ (\ref{cor:selectiontime})\\
 & Select one from each disjoint pair & Weak NPC (\ref{thm:partitionmatroid})\\
 \bottomrule
 \end{tabularx}
 \vspace{2pt}
 \parbox{\textwidth}{\footnotesize NPC denotes NP-complete; strong and weak refer to numerical complexity. For the matroid result, polynomial time assumes polynomial-time independence tests. Numbers in parentheses identify the corresponding results.}
\end{table}

%One natural open question is whether \MaxTar{} remains polynomial-time solvable when all acquirers have equal sizes and capacity two, but the eligibility graph is arbitrary. 
%Several questions remain open within the present framework. In particular, we have not classified the complexity of \MaxTar{} when all acquirers have equal size, capacity is two, and eligibility is arbitrary. It would also be of interest to investigate approximation guarantees for maximizing the number of acquired targets subject to a strict HHI-increase budget. Approximation results for the sum of squared machine loads do not directly provide relative guarantees for the increase in HHI, since the initial sum of squares is subtracted and the number of acquisitions is variable. A further direction is to characterize tractable constraints for HHI maximization beyond unrestricted cardinality selection and to investigate parameterized algorithms for the constrained problem. Finally, the acquisition model assumes that firm sizes add without any change in market size or competitors' sizes, and that only one level of acquisitions is allowed. Extending the model to account for interdependent admissibility, uncertain market shares, or other exogenous constraints would require additional economic and algorithmic considerations.

\section*{Acknowledgements}
ChatGPT was used to assist with drafting the introduction, improving the grammar and fluency of the text, and simplifying several algorithms. 

%\bibliographystyle{plain}
%\bibliography{HHI_references}

\end{document}